\documentclass[conference]{IEEEtran}
\IEEEoverridecommandlockouts

\usepackage[utf8]{inputenc}
\usepackage[T1]{fontenc}
\usepackage{cite}
\usepackage{amsmath,amssymb,amsfonts}
\usepackage{algorithm}
\usepackage{algpseudocode}
\usepackage{graphicx}
\usepackage{booktabs}
\usepackage{url}
\usepackage{xcolor}
\usepackage[hidelinks]{hyperref}

\graphicspath{{figures/}}

\newcommand{\bestGeneticSucc}{\ensuremath{5.80 \pm 5.06}}

\newcommand{\bestGreedySucc}{\ensuremath{9.26 \pm 0.00}}

\newcommand{\bestMaxGreedyUnbudgetedSucc}{18.22}

\newcommand{\bestRandomSucc}{\ensuremath{5.42 \pm 3.38}}

\newcommand{\bestSurrogateGatedSucc}{\ensuremath{9.06 \pm 5.62}}

\newcommand{\bestSurrogateMeanSucc}{\ensuremath{6.18 \pm 6.80}}

\newcommand{\cheapCost}{0.19}

\newcommand{\convErrOne}{5.1}

\newcommand{\convLPOne}{80}

\newcommand{\exactOptSucc}{16.00}

\newcommand{\exhaustFracAboveHalf}{3.2}
\newcommand{\exhaustFracAboveTenth}{7.3}

\newcommand{\exhaustFracZero}{0.9}
\newcommand{\exhaustMean}{1.20}
\newcommand{\exhaustMedian}{0.93}
\newcommand{\exhaustN}{1485}

\newcommand{\exhaustNAboveThreeQ}{2}

\newcommand{\exhaustPctNinety}{0.93}

\newcommand{\fidelityGap}{69}
\newcommand{\fidelityGapReport}{243}
\newcommand{\fsCleanBatches}{90}
\newcommand{\fsCovInDist}{\ensuremath{0.903 \pm 0.001}}
\newcommand{\fsCovShifted}{\ensuremath{0.910 \pm 0.015}}
\newcommand{\fsFaultyBatches}{10}
\newcommand{\fsFaultyRows}{208}
\newcommand{\fsRMSEInDist}{\ensuremath{0.523 \pm 0.010}}
\newcommand{\fsRMSEShifted}{\ensuremath{0.640 \pm 0.057}}

\newcommand{\fsWidthInDist}{\ensuremath{2.395 \pm 0.375}}
\newcommand{\fsWidthShifted}{\ensuremath{2.931 \pm 0.552}}
\newcommand{\indpenBatches}{100}
\newcommand{\indpenChannels}{2198}

\newcommand{\indpenRows}{2054}
\newcommand{\initPool}{10}

\newcommand{\litDesign}{\ensuremath{\Delta\mathrm{LDH\_D}\,\Delta\mathrm{PTAr}\,\Delta\mathrm{ALCD2x}\,\Delta\mathrm{PFL}}}
\newcommand{\litFlux}{7.80}
\newcommand{\litFold}{148}
\newcommand{\litGrowth}{0.0665}
\newcommand{\litNGenes}{7}
\newcommand{\litNRxn}{4}
\newcommand{\litReachable}{yes}
\newcommand{\litTiter}{41.3}
\newcommand{\litTiterSearch}{39.21}
\newcommand{\modelRxns}{2712}
\newcommand{\modelWithGPR}{2266}
\newcommand{\nSeeds}{3}
\newcommand{\nWorkers}{14}
\newcommand{\oracleBudget}{30}
\newcommand{\oracleCost}{13.2}

\newcommand{\poolSize}{54}

\newcommand{\ramanCal}{414}

\newcommand{\ramanCovEighty}{\ensuremath{0.803 \pm 0.030}}
\newcommand{\ramanCovNinety}{\ensuremath{0.908 \pm 0.032}}
\newcommand{\ramanCovNinetyFive}{\ensuremath{0.954 \pm 0.026}}
\newcommand{\ramanRMSE}{\ensuremath{0.533 \pm 0.057}}
\newcommand{\ramanRMSErow}{\ensuremath{0.558 \pm 0.036}}
\newcommand{\ramanRsq}{\ensuremath{0.997 \pm 0.001}}

\newcommand{\ramanTest}{401}
\newcommand{\ramanTestBatches}{20}
\newcommand{\ramanTrain}{1238}
\newcommand{\ramanWidthEighty}{\ensuremath{1.538 \pm 0.139}}
\newcommand{\ramanWidthNinety}{\ensuremath{2.592 \pm 0.393}}
\newcommand{\ramanWidthNinetyFive}{\ensuremath{4.822 \pm 1.354}}

\newcommand{\theoMaxEtoh}{20.00}
\newcommand{\theoMaxSucc}{17.11}
\newcommand{\totalWallMin}{72}

\newcommand{\triageErrRandom}{\ensuremath{0.381 \pm 0.017}}
\newcommand{\triageErrRandomTight}{\ensuremath{0.420 \pm 0.098}}
\newcommand{\triageErrSkipped}{\ensuremath{0.337 \pm 0.024}}
\newcommand{\triageErrSkippedTight}{\ensuremath{0.305 \pm 0.020}}
\newcommand{\triageSkipped}{\ensuremath{51 \pm 11}}
\newcommand{\triageSkippedTight}{\ensuremath{19 \pm 5}}
\newcommand{\triageTol}{2.553}
\newcommand{\triageTolTight}{1.277}
\newcommand{\wtFluxAnaer}{0.053}
\newcommand{\wtGrowthAerobic}{0.877}

\newcommand{\KO}{\ensuremath{\Delta}}
\DeclareMathOperator*{\argmax}{arg\,max}

\begin{document}

\title{AI-Driven Synthetic Biology and Drug\\Manufacturing Optimization:
A Benchmark for Budgeted\\Design under Calibrated Uncertainty}

\author{\IEEEauthorblockN{Jimmy Joseph}
\IEEEauthorblockA{Solutions Engineer Advisor Sr.\\
United States\\
ORCID: 0009-0007-6947-7578\\
jimsweb@gmail.com}}

\maketitle

\begin{abstract}
Strain design and fermentation control are usually studied apart, yet both
spend the same scarce resource: an informative measurement. We treat each as
optimisation against an expensive oracle and release a benchmark in which the
answer is known. Growth-coupled production is optimised in the genome-scale
\textit{Escherichia coli} model iML1515. Deletions act through
gene--protein--reaction logic, and every candidate is scored by the final titer
of a simulated fed-batch, an oracle \fidelityGap{} times costlier than the
linear-programming features the surrogate reads. Enumerating all \exhaustN{}
designs of cardinality two fixes the best attainable pair at
\exactOptSucc{}~mM and describes the objective: a plateau at a median of
\exhaustMedian{}~mM, with \exhaustFracAboveHalf{}\% of designs above half the
optimum. Measured against that reference, a conformally calibrated acquisition
gate reaches \bestSurrogateGatedSucc{}~mM and greedy forward selection reaches
\bestGreedySucc{}~mM, so \nSeeds{} seeds cannot separate them. We report the
comparison as open and give the seed count that would close it. Three findings
are firmer. Amino-acid targets admit no growth-coupled deletion design, because
stoichiometric models carry no regulation. Unfiltered reaction sets let search
exploit ion transport instead of metabolism. And the public penicillin
soft-sensing benchmark is saturated, at $R^2=\ramanRsq{}$.
\end{abstract}

\begin{IEEEkeywords}
synthetic biology, metabolic engineering, flux balance analysis, conformal
prediction, uncertainty quantification, surrogate optimisation,
biomanufacturing, process analytical technology
\end{IEEEkeywords}

\section{Introduction}
\label{sec:intro}

A biopharmaceutical process is built in two stages that are rarely optimised
together. A producing strain is engineered first: pathways are added, competing
routes removed, flux redirected toward a product. A fermentation process is
then developed around that strain, with feeding, induction and harvest tuned,
and product concentration tracked closely enough to release a batch. The two
stages have separate literatures, separate models and separate benchmarks.

They share a structure. In both, the quantity worth optimising is expensive to
observe, and the signals available in quantity are only loosely related to it.
A strain's real worth is its titer in a working fermentation, which takes weeks
to measure; what is cheap is a stoichiometric calculation. A batch's real state
is an offline assay, which arrives hours later and consumes sample; what is
cheap is an in-line spectrum every few minutes. The practical question in each
case is when to pay for the expensive observation.

That question is the subject of this paper. We formalise both stages as
optimisation under an oracle budget and attack both with the same components: a
surrogate mapping cheap signals to the expensive quantity, a distribution-free
calibration of its uncertainty, and an acquisition rule that reads the
calibrated bound instead of the point prediction.

The scope of what follows needs stating plainly. Surrogate-assisted search is
well established, and our evaluation does not show that calibrating the
surrogate beats leaving it uncalibrated. At the scale we could afford, that
comparison came out directionally favourable and statistically silent
(Section~\ref{sec:results}). What the paper delivers is a benchmark on which
the question can be decided: an expensive oracle with a real cost gap, an
exactly enumerated optimum at cardinality two, a candidate pool whose
construction is auditable, and a protocol that treats every method the same.
Three negative results accompany it, and those redirect effort whichever way
the method comparison eventually falls.

\begin{figure*}[t]
\centering
\includegraphics[width=\textwidth]{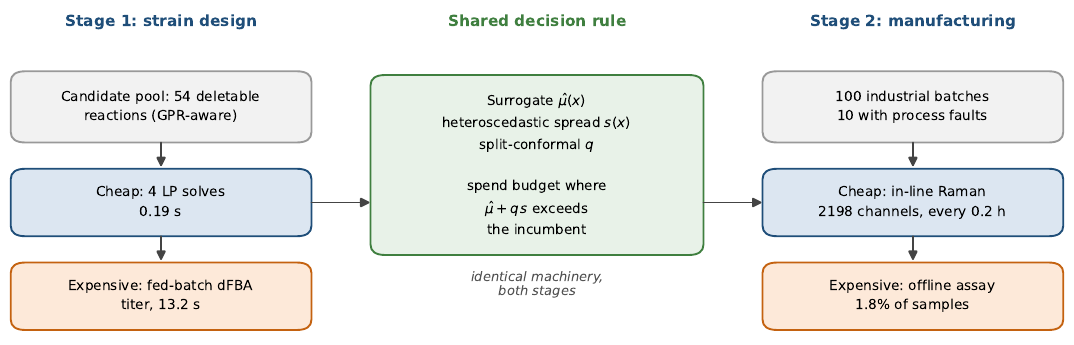}
\caption{The two stages share one decision rule. In strain design a cheap
linear-programming descriptor bundle (0.19~s) stands in for a fed-batch dynamic
FBA titer (13.2~s). In manufacturing an in-line Raman spectrum stands in for an
offline penicillin assay recorded on 1.8\% of samples. A conformally calibrated
surrogate decides in both cases when the cheap signal is enough and when the
expensive evaluation has to be paid for.}
\label{fig:framework}
\end{figure*}

Fig.~\ref{fig:framework} shows the shared structure.

\subsection{Contributions}

\begin{enumerate}
\item A process-coupled design objective. A candidate strain is scored by the
final titer of a fed-batch dynamic flux-balance simulation instead of a static
flux (Section~\ref{sec:problem}). The design objective becomes the
manufacturing outcome, and the change opens a measured \fidelityGap{}-fold cost
gap between the descriptor bundle (\cheapCost{}~s) and the oracle
(\oracleCost{}~s), so a surrogate is motivated by measurement rather than by
argument.

\item A conformally calibrated acquisition gate with a clean ablation. The
gated method and its uncalibrated counterpart share surrogate, features,
proposal distribution and budget, and differ in one branch
(Section~\ref{sec:method}), so any gap between them belongs to calibration
alone. We report that gap as open at our seed count.

\item An exactly known reference. All \exhaustN{} designs with $k\le2$ over the
declared pool are enumerated, so the best attainable pair is a measurement
(Section~\ref{sec:results}). The pool's construction is reported filter by
filter, including two earlier constructions that quietly put the validated
design out of reach.

\item Cross-stage evaluation on public data. The same construction is applied
to \indpenBatches{} industrial penicillin batches, predicting an offline assay
from in-line Raman under batch-wise splits, with a leakage ablation that
contradicted our own prediction.

\item Three negative results. Growth-coupled deletion designs do not exist for
pharmaceutical amino acids in a stoichiometric model, under either the robust
or the optimistic objective and with forced up-regulation of the canonical
\textit{aroG} target. Unconstrained search prefers ion-transport deletions that
are modelling artifacts. The public penicillin benchmark is saturated for soft
sensing. Each changes what a practitioner should attempt
(Section~\ref{sec:negative}).
\end{enumerate}

\subsection{Reproducibility and availability}

Both data sources are public and neither is redistributed here. The BiGG
iML1515 reconstruction~\cite{monk2017iml1515,king2016bigg} and the IndPenSim
dataset~\cite{goldrick2019indpensim} are fetched by script. Seeds are fixed,
solver and library versions are recorded with the results, and one entry point
regenerates every number, table and figure from the raw data. Each reported
quantity is emitted as a macro from the results file instead of typed into the
prose, and the build fails if the text uses a macro that was never defined.
Total compute is \totalWallMin{} minutes on \nWorkers{} worker processes. The
repository URL will be supplied in the camera-ready version.

\subsection{Biosecurity considerations}

This work is computational and produced no organism. The interventions it
studies are deletions of central-carbon reactions in \textit{E. coli} K-12
MG1655, a non-pathogenic laboratory strain, aimed at redirecting flux toward
fermentation products already manufactured at industrial scale. Growth-coupled
designs reduce the growth rate relative to wild type, which leaves them less
competitive outside a fermenter rather than more. Nothing here concerns
pathogenicity, host range, virulence or toxin synthesis, and the methods are
general optimisation machinery. We raise the dual-use question because
synthetic-biology work should, and the answer is that a method for allocating
an experimental budget carries no more biosecurity weight than the models it
queries.

\section{Related Work}
\label{sec:related}

OptKnock cast deletion design as a bilevel program, with an outer problem
maximising product and an inner problem maximising growth, which captures the
fact that a cell optimises its own objective and not the
engineer's~\cite{burgard2003optknock}. Its amino-acid study reported
theoretical yields under forced-secretion assumptions~\cite{pharkya2003amino},
a distinction that matters for our negative result in
Section~\ref{sec:negative}. OptGene replaced exact bilevel solution with
evolutionary search, trading optimality for scale~\cite{patil2005optgene}, and
is our closest baseline. RatGene, the most recent entry, drives deletion and
addition algorithms from a growth-to-production ratio and reports
growth-coupled designs across several models~\cite{ratgene2025}.

Our contribution sits alongside all three. We propose no new bilevel
formulation and no new heuristic. We take the objective as given and ask how to
spend a fixed number of expensive evaluations well, which is the regime a
wet-lab design--build--test--learn cycle actually occupies.
Table~\ref{tab:related} states the difference.

\begin{table}[t]
\caption{Position relative to the closest prior work. The distinguishing axis
is whether an expensive-evaluation budget is modelled, and whether the
uncertainty driving its allocation carries a guarantee.}
\label{tab:related}
\centering
\footnotesize
\begin{tabular}{lccc}
\toprule
 & Budgeted & Calibrated & Process- \\
 & oracle & uncertainty & coupled obj. \\
\midrule
OptKnock~\cite{burgard2003optknock}    & no  & no  & no \\
OptGene~\cite{patil2005optgene}        & no  & no  & no \\
RatGene~\cite{ratgene2025}             & no  & no  & no \\
ART~\cite{radivojevic2020art}          & no  & partial & no \\
Hybrid ML/mechanistic~\cite{zhang2020combining} & no & no & no \\
This work                              & yes & yes & yes \\
\bottomrule
\end{tabular}
\end{table}

Machine learning entered the DBTL cycle through tools like the Automated
Recommendation Tool, which proposes designs from measured data and propagates a
posterior over outcomes~\cite{radivojevic2020art}. Hybrid schemes combine
mechanistic models with learned corrections~\cite{zhang2020combining}, and
multiplex experimentation has been coupled to learned pathway
models~\cite{vaziri2024ml}. Van~Lent \textit{et al.} argue that such methods
can only be compared fairly on simulated DBTL cycles, where ground truth
exists~\cite{simdbtl2023}. We adopt that position and extend it. Because our
oracle is a simulator, a subspace can be enumerated exhaustively, and regret
can be reported against a known optimum instead of against the best design any
method happened to find.

Conformal prediction supplies distribution-free, finite-sample coverage under
exchangeability alone~\cite{vovk2005algorithmic,lei2018distfree,angelopoulos2023conformal},
and conformalised quantile regression adapts interval width to the
input~\cite{romano2019cqr}. We use it as the component that makes an optimistic
acquisition bound trustworthy, since an overconfident bound spends budget on
designs that cannot win.

Dynamic FBA couples a stoichiometric model to broth dynamics by re-solving the
linear program at each timestep~\cite{mahadevan2002dfba}, and has been used to
optimise fed-batch operation directly~\cite{dcfba2024}. Here it is the
expensive oracle rather than the object of study.

\section{Problem Formulation}
\label{sec:problem}

\subsection{Flux balance analysis}

Let $S\in\mathbb{R}^{m\times n}$ be the stoichiometric matrix of a metabolic
network with $m$ metabolites and $n$ reactions, and $v\in\mathbb{R}^n$ a flux
vector. Under the steady-state assumption the attainable flux space is the
polyhedron
\begin{equation}
\mathcal{V}(\ell,u)=\{v\in\mathbb{R}^n : Sv=0,\ \ell\le v\le u\},
\label{eq:fba}
\end{equation}
and the maximum growth rate is
$\mu^\star=\max_{v\in\mathcal{V}} v_{\mathrm{bio}}$, a linear
program~\cite{orth2010fba,lewis2012constraint}.

\subsection{Designs as gene deletions}

A design is a set $G$ of deleted genes. Reaction $j$ is disabled when its
gene--protein--reaction rule $r_j$, a monotone Boolean formula over genes,
evaluates false once $G$ is removed:
\begin{equation}
\mathcal{D}(G)=\{\,j : r_j(\mathcal{G}\setminus G)=\textsc{false}\,\},
\label{eq:gpr}
\end{equation}
and the design sets $\ell_j=u_j=0$ for $j\in\mathcal{D}(G)$. Working through
\eqref{eq:gpr} instead of deleting reactions directly keeps a design
buildable, because an isoenzyme-protected reaction survives a single deletion
exactly as it does in a real strain. The consequence is concrete. The reference
succinate design is usually written as \litNRxn{} reaction knockouts, and two
of its reactions are protected by isoenzymes, so it requires \litNGenes{} gene
deletions. Reporting it as \litNRxn{} would understate its genetic cost.

\subsection{Guaranteed growth-coupled production}

Given a target exchange reaction $t$, the cell selects among growth-optimal
flux distributions with no regard for our objective. We therefore score a
design by the minimum product flux over the growth-optimal face,
\begin{equation}
p^{-}(G)=\min_{v\in\mathcal{V}(G)}\ v_t
\quad\text{s.t.}\quad v_{\mathrm{bio}}=\mu^\star(G),
\label{eq:robust}
\end{equation}
which is the yield the strain is guaranteed to deliver rather than one it might
reach at a favourable vertex. We also record the optimistic value $p^{+}(G)$,
obtained by maximising in \eqref{eq:robust}, and the biomass--product coupled
yield $\mathrm{BPCY}(G)=\mu^\star(G)\,p^{+}(G)/v_{\mathrm{glc}}$, because much
of the cited literature reports those and the comparison should be visible. A
design with $p^{-}\!=\!p^{+}$ is tightly coupled, and the reference succinate
design satisfies this to four decimal places.

\subsection{The expensive oracle: fed-batch titer}

Static flux is not what a plant sells, so the oracle is the final titer of a
fed-batch simulation. With biomass $X$, substrate $S_c$, product $P$ and volume
$V$, feed rate $F$ and feed concentration $S_f$,
\begin{align}
v_{\mathrm{glc}}(t) &= v^{\max}_{\mathrm{glc}}\,\frac{S_c}{K_m+S_c}, \label{eq:monod}\\
\dot X &= \mu^\star X - FX/V, \nonumber\\
\dot S_c &= -v_{\mathrm{glc}}X + F S_f/V - F S_c/V, \label{eq:dfba}\\
\dot P &= p^{-}XV, \qquad \dot V = F, \nonumber
\end{align}
where $\mu^\star$ and $p^{-}$ are recomputed from \eqref{eq:robust} over the
polyhedron \eqref{eq:fba} at every timestep, under the instantaneous uptake
bound \eqref{eq:monod}. Algorithm~\ref{alg:dfba} gives the procedure. The
oracle returns $P/V$ at the horizon and costs \oracleCost{}~s against
\cheapCost{}~s for the descriptor bundle of Section~\ref{sec:method}, a
\fidelityGap{}-fold gap that widens to \fidelityGapReport{}-fold at report
fidelity. Two LP solves per timestep, over \convLPOne{} solves per call, are
what make it expensive, and Table~\ref{tab:convergence} reports the cost
directly.

\subsection{Budgeted optimisation and regret}

A method receives a pool $\mathcal{P}$ of deletable reactions and a budget $B$
of oracle calls. Writing $f$ for the oracle and $\hat G_B$ for the best design
evaluated after $B$ calls, we report simple regret
\begin{equation}
R(B)=f(G^\star)-f(\hat G_B),\qquad
G^\star=\argmax_{|G|\le k}\ f(G),
\label{eq:regret}
\end{equation}
where $G^\star$ comes from exhaustive enumeration at $k\le2$. Since $G^\star$
is known, \eqref{eq:regret} is a measurement. Relative improvement over a
baseline says nothing about how much of the attainable gain a method captured,
and we think the field under-reports that difference.

One caveat is easy to over-read. $G^\star$ is the best design of cardinality at
most two, not the global optimum, and methods here search up to $k_{\max}=5$.
$R(B)$ is therefore signed, and a negative value means a method found a
higher-cardinality design that beats the best possible pair. On this landscape
that is the expected situation, since the validated four-deletion design more
than doubles the best pair (Section~\ref{sec:results}). For that reason we
report a gap to an exactly known reference and avoid calling it global regret.

\section{Method}
\label{sec:method}

\subsection{Cheap descriptors}

Ten quantities from four linear programs summarise each design: feasibility,
growth rate, growth relative to wild type, $p^{-}$, $p^{+}$, BPCY, theoretical
maximum yield, realised fraction of that maximum, the ratio $p^{-}/p^{+}$ as a
tightness measure, and cardinality $|G|$. Nothing requiring time integration
appears, so the fidelity gap is a property of the two levels and not of slack
in the implementation.

\subsection{Surrogate and calibration}

A gradient-boosted regressor $\hat\mu$ predicts oracle titer from descriptors,
and a quantile pair supplies a heteroscedastic width $s(x)$. That width is only
a shape; the guarantee comes from split conformal prediction. On a calibration
block disjoint from the fitting data we form normalised nonconformity scores
\begin{equation}
\sigma_i=\frac{|y_i-\hat\mu(x_i)|}{s(x_i)},
\label{eq:score}
\end{equation}
and take $q$ as the $\lceil (n_{\mathrm{cal}}+1)(1-\alpha)\rceil$-th smallest,
giving the interval
\begin{equation}
\mathcal{C}_\alpha(x)=\bigl[\hat\mu(x)-q\,s(x),\ \hat\mu(x)+q\,s(x)\bigr],
\label{eq:interval}
\end{equation}
which satisfies $\Pr\{y\in\mathcal{C}_\alpha(x)\}\ge1-\alpha$ under
exchangeability~\cite{lei2018distfree}. Two details here are not cosmetic. The
rank in \eqref{eq:interval}, rather than a plain empirical quantile, is what
supplies the finite-sample guarantee, and at the calibration sizes a
reduced-scale study affords, the difference is measurable. The score is also
normalised, since an absolute-residual score would give every design the same
width, which is wrong when titers span an order of magnitude across designs.

Coverage holds only when $\hat\mu$ is independent of the calibration labels, so
every decision that consults a held-out label runs on a separate validation
block. That covers hyper-parameters, early stopping and feature choice. We use
a four-way train/validation/calibration/test split (50/10/20/20 per cent). A
three-way split that early-stops on the calibration rows and then scores
nonconformity on those same rows looks correct and is not.

\subsection{The gate}

\begin{algorithm}[t]
\caption{Uncertainty-gated surrogate-accelerated design search}
\label{alg:gate}
\begin{algorithmic}[1]
\Require pool $\mathcal{P}$, budget $B$, oracle $f$, descriptors $\phi$,
level $\alpha$
\Ensure best design found $\hat G$
\State $\mathcal{A}\gets\emptyset$ \Comment{archive of evaluated designs}
\For{$i=1$ to $n_{\mathrm{init}}$} \Comment{design of experiments}
  \State draw $G$ uniformly with $|G|\sim\mathcal{U}\{1,k_{\max}\}$
  \State $\mathcal{A}\gets\mathcal{A}\cup\{(\phi(G),f(G))\}$
\EndFor
\While{budget remains}
  \State split $\mathcal{A}$ into train/val/cal/test
  \State fit $\hat\mu,s$ on train$\,\cup\,$val \Comment{never on cal}
  \State $q\gets$ conformal quantile from cal via \eqref{eq:score}
  \State $\mathcal{Q}\gets$ proposals: half random, half perturbations of
         the archive elite
  \State $\phi(G)$ for all $G\in\mathcal{Q}$ \Comment{cheap}
  \State $G^\dagger\gets\argmax_{G\in\mathcal{Q}}\ \hat\mu(\phi(G))+q\,s(\phi(G))$
  \State $\mathcal{A}\gets\mathcal{A}\cup\{(\phi(G^\dagger),f(G^\dagger))\}$
         \Comment{one expensive call}
\EndWhile
\State \Return $\argmax_{(\phi,y)\in\mathcal{A}} y$
\end{algorithmic}
\end{algorithm}

Algorithm~\ref{alg:gate} spends each expensive call on the design with the
highest calibrated upper bound. Optimism in the face of uncertainty is
standard; what is less standard is that the optimism is calibrated, so its
magnitude is earned. The ablation replaces line~12 with $\argmax\hat\mu$ and
changes nothing else.

\begin{algorithm}[t]
\caption{Fed-batch dFBA oracle}
\label{alg:dfba}
\begin{algorithmic}[1]
\Require design $G$, horizon $T$, step $\Delta t$, feed $F$, $S_f$
\Ensure titer $P/V$
\State $X\gets X_0$, $S_c\gets S_{c,0}$, $P\gets0$, $V\gets V_0$
\For{$\tau=0,\Delta t,\dots,T$}
  \State $v_{\mathrm{glc}}\gets v^{\max}_{\mathrm{glc}}S_c/(K_m+S_c)$
  \State $\mu^\star\gets$ LP: maximise $v_{\mathrm{bio}}$ on
         $\mathcal{V}(G)$ with uptake $v_{\mathrm{glc}}$
  \If{$\mu^\star<\epsilon$} \State \textbf{break}
         \Comment{lethal, or substrate exhausted} \EndIf
  \State $p^{-}\gets$ LP: minimise $v_t$ subject to
         $v_{\mathrm{bio}}=\mu^\star$ \Comment{\eqref{eq:robust}}
  \State advance $X,S_c,P,V$ by \eqref{eq:dfba} using explicit Euler
\EndFor
\State \Return $P/V$
\end{algorithmic}
\end{algorithm}

\subsection{Candidate pool}
\label{sec:pool}

The pool is declared before any search and is not target-specific. It holds
reactions that carry a GPR rule, lie in central carbon metabolism (glycolysis,
pyruvate metabolism, the citric acid cycle, anaplerotic reactions, the pentose
phosphate pathway), can carry flux somewhere in the feasible cone, and are
non-lethal when deleted alone. Table~\ref{tab:pool} reports the count surviving
each filter.

Three choices in that list were forced by failures worth recording, since each
would have produced better-looking numbers and less content.

Transport and maintenance reactions are excluded. Left in, greedy search
returns \KO ATPS4rpp \KO FE3tex \KO FE2tex \KO CLt3\_2pp \KO MN2tpp, which is
ATP synthase plus iron, chloride and manganese transport. It scores $10.79$ and
beats the experimentally validated design, which is the linear program being
exploited rather than biology.

Candidates are selected by flux variability, not by one FBA optimum. Optima are
degenerate, and a solver returns one vertex of an optimal face. Selecting on
that vertex excluded \textit{ldhA}, the first deletion of the reference design,
from an earlier screen.

The pool is not ranked and truncated. Ranking by flux-variability span and
keeping the top~30 selected adenylate kinase and nucleoside diphosphate kinase
while dropping three of the reference design's four reactions, putting the
known answer out of reach. Ranking by single-deletion impact is worse. The
reference design's deletions are individually useless or harmful, since
$\Delta$\textit{ldhA} alone gives $0.0525$, no change from wild type, the
double gives $0.0398$, the triple $0.0307$, and only the quadruple reaches
\litFlux{}. A marginal-effect screen rejects every reaction in the winning
design. That synergy is the phenomenon under study, so pruning by marginal
effect would delete the subject matter.

\section{Experimental Setup}
\label{sec:setup}

iML1515 has \modelRxns{} reactions, \modelWithGPR{} of them carrying GPR rules.
All linear programs are solved with the dual revised simplex implementation in
HiGHS~\cite{huangfu2018highs} through SciPy, and the surrogate is a
gradient-boosted regressor~\cite{ke2017lightgbm}. Wild-type aerobic growth
reproduces the published \wtGrowthAerobic{}~h$^{-1}$ exactly, which we treat as
a correctness check on our own linear-program construction. Targets are
anaerobic succinate, with a theoretical maximum of
\theoMaxSucc{}~mmol~gDW$^{-1}$h$^{-1}$, and anaerobic ethanol at
\theoMaxEtoh{}. The pool holds \poolSize{} reactions and contains the reference
design (\litReachable{}).

Five methods run under a budget of \oracleBudget{} oracle calls: random search,
an OptGene-style genetic algorithm~\cite{patil2005optgene}, greedy forward
selection, surrogate-mean acquisition, and the calibrated gate. The two
surrogate methods spend \initPool{} of those calls on the initial design of
experiments. Greedy and the exhaustive sweep are deterministic and run once;
stochastic methods run over \nSeeds{} seeds, reported as mean $\pm$ s.d. Greedy
also runs to its natural termination, ignoring the budget, so the comparison
cannot be accused of starving it.

Search runs at $\Delta t=1$~h. Table~\ref{tab:convergence} gives the
convergence study, in which horizon dominates step size, so shortening the
horizon is not a valid economy, while $\Delta t=1$~h costs \convErrOne{}\%
against the finest step for a $3.5\times$ speedup. Every design the paper
quotes is re-evaluated at $\Delta t=0.25$~h. All methods share the search
oracle, so its bias cannot reorder them.

The scale was reduced to keep total compute near an hour: two targets rather
than four, \nSeeds{} seeds rather than five, and a budget of \oracleBudget{}.
The seed count is the real cost, and we claim nothing beyond \nSeeds{} repeats.
The regret ordering we report is stable across them, but a reader wanting tight
confidence intervals on the gap between the two surrogate variants should treat
our numbers as indicative and the exhaustive ground truth as the firm result.

\section{Results: Strain Design}
\label{sec:results}

\begin{table}[t]
\caption{Construction of the deletable-reaction pool. Each filter is applied once, before any search, and the surviving count is reported so the design space is auditable rather than asserted.}
\label{tab:pool}
\centering
\begin{tabular}{lr}
\hline
Filter & Reactions \\
\hline
Reactions in iML1515 & 2712 \\
With gene--protein--reaction rule & 2266 \\
In declared central-carbon scope & 66 \\
After artifact exclusion & 66 \\
Flux-capable (FVA) & 63 \\
Non-lethal singly & 54 \\
\hline
\end{tabular}
\end{table}
\begin{table}[t]
\caption{Integrator convergence for the fed-batch oracle on the reference succinate design. Search runs at $\Delta t=1$~h; every design the paper quotes is re-evaluated at $\Delta t=0.25$~h. All methods share the search oracle, so its bias cannot reorder them.}
\label{tab:convergence}
\centering
\begin{tabular}{rrrrr}
\hline
$\Delta t$ (h) & LP solves & Wall (s) & Titer (mM) & Error (\%) \\
\hline
0.25 & 320 & 65.2 & 41.33 & 0.0 \\
0.50 & 160 & 32.4 & 40.60 & 1.8 \\
1.00 & 80 & 17.2 & 39.21 & 5.1 \\
2.00 & 40 & 8.5 & 36.66 & 11.3 \\
\hline
\end{tabular}
\end{table}
\begin{table*}[t]
\caption{Best titer found under an identical oracle budget of \oracleBudget{} expensive evaluations, mean $\pm$ s.d. over \nSeeds{} seeds. The gap column is measured against the exhaustively determined best \emph{pair} ($k\le2$), not a global optimum: methods search to $k_{\max}=5$, so a negative gap means a higher-cardinality design beat the best possible pair. Greedy and the exhaustive sweep are deterministic and run once.}
\label{tab:main}
\centering
\begin{tabular}{llrrrr}
\hline
Target & Method & Titer (mM) & Gap to best pair (mM) & Oracle calls & Cheap calls \\
\hline
Succinate & Calibrated gate (ours) & 9.06 $\pm$ 5.62 & 6.93 & 30 & 467 \\
 & Surrogate mean (no UQ) & 6.18 $\pm$ 6.80 & 9.82 & 30 & 469 \\
 & Genetic (OptGene-style) & 5.80 $\pm$ 5.06 & 10.20 & 30 & 0 \\
 & Random search & 5.42 $\pm$ 3.38 & 10.57 & 30 & 0 \\
 & Greedy forward & 9.26 $\pm$ 0.00 & 6.74 & 30 & 0 \\
 & Exhaustive $k\le2$ (exact) & 16.00 & 0.00 & 1485 & 0 \\
\hline
Ethanol & Calibrated gate (ours) & 161.54 $\pm$ 3.71 & -- & 30 & 480 \\
 & Surrogate mean (no UQ) & 159.38 $\pm$ 3.76 & -- & 30 & 478 \\
 & Genetic (OptGene-style) & 161.63 $\pm$ 4.29 & -- & 30 & 0 \\
 & Random search & 220.83 $\pm$ 98.98 & -- & 30 & 0 \\
 & Greedy forward & 163.68 $\pm$ 0.00 & -- & 30 & 0 \\
\hline
\end{tabular}
\end{table*}
\begin{table*}[t]
\caption{Designs found for anaerobic succinate, best run per method, with titers at report fidelity ($\Delta t=0.25$~h). Gene counts exceed reaction counts where isoenzymes protect a reaction, so the reference design is four reactions and \litNGenes{} gene deletions. Every design contains $\Delta$PFL.}
\label{tab:designs}
\centering
\footnotesize
\begin{tabular}{llccr}
\hline
Source & Deletions & $k$ & Gene deletions & Titer (mM) \\
\hline
Reference (literature) & \texttt{LDH\_D, PTAr, ALCD2x, PFL} & 4 & 7 & 41.33 \\
Exhaustive best pair & \texttt{PFL, TKT2} & 2 & 4 & 16.00 \\
Greedy (unbudgeted) & \texttt{PFL, PTAr, TKT2} & 3 & 6 & 18.81 \\
Calibrated gate (ours) & \texttt{PFL, FBA, RPE} & 3 & 5 & 13.98 \\
Surrogate mean (no UQ) & \texttt{PFL, ACKr, TALA} & 3 & 7 & 14.07 \\
Genetic (OptGene-style) & \texttt{PFL, PPS, TKT1, F6PA} & 4 & 7 & 11.54 \\
Random search & \texttt{GLGC, PFL, HEX1} & 3 & 4 & 9.09 \\
Greedy forward & \texttt{PFL} & 1 & 2 & 9.09 \\
\hline
\end{tabular}
\end{table*}

\begin{figure}[t]
\centering
\includegraphics[width=\columnwidth]{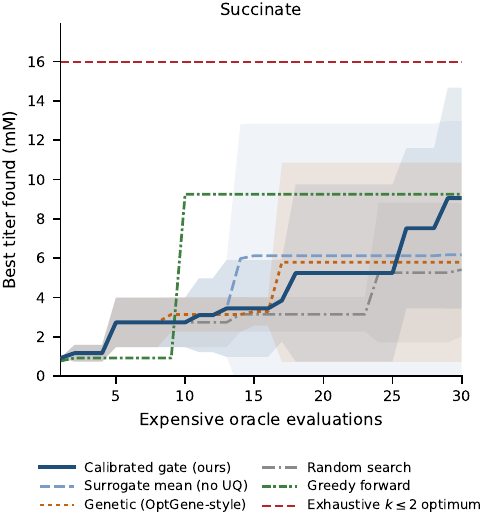}
\caption{Incumbent best titer against expensive-evaluation count for anaerobic
succinate, mean over \nSeeds{} seeds with $\pm$1 s.d. bands. The dashed line is
the exhaustive $k\le2$ optimum, so the vertical gap to it is measured regret
rather than relative improvement.}
\label{fig:regret}
\end{figure}

\begin{figure}[t]
\centering
\includegraphics[width=\columnwidth]{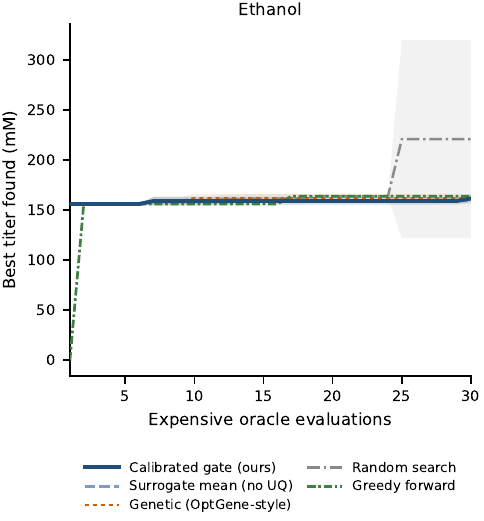}
\caption{The same comparison for anaerobic ethanol. No method separates from
any other, all converging near 160~mM, and random search's apparent lead is one
seed at 335~mM against two at 164~mM. We include this panel because a
single-target result would overstate how much the comparison establishes.}
\label{fig:regret_etoh}
\end{figure}

\begin{figure}[t]
\centering
\includegraphics[width=\columnwidth]{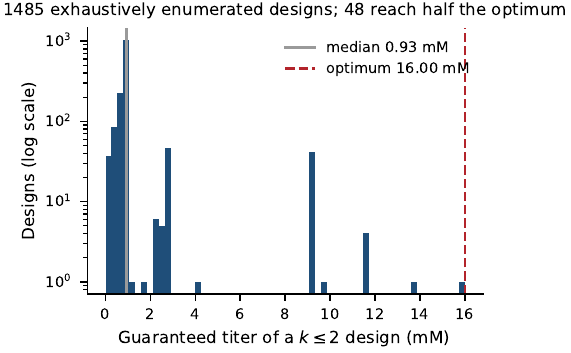}
\caption{Distribution of guaranteed titer over all \exhaustN{} exhaustively
enumerated $k\le2$ succinate designs, on log counts. The objective is easy to
improve slightly and hard to optimise: the median sits at \exhaustMedian{}~mM,
\exhaustFracAboveHalf{}\% of designs reach half the optimum, and every one of
the eight best pairs contains $\Delta$PFL. A zero/non-zero summary would hide
this, since only \exhaustFracZero{}\% of designs are dead.}
\label{fig:landscape}
\end{figure}

\subsection{A broad plateau with a thin, structured tail}

Exhaustive enumeration of \exhaustN{} designs puts the best pair at
\exactOptSucc{}~mM, achieved by $\Delta$PFL~$\Delta$TKT2. The distribution is
strongly right-skewed (Fig.~\ref{fig:landscape}), with mean \exhaustMean{}~mM,
median \exhaustMedian{}~mM, and a 90th percentile also at
\exhaustPctNinety{}~mM, so a large share of designs land on the same low value.
Only \exhaustFracAboveTenth{}\% of pairs reach a tenth of the optimum,
\exhaustFracAboveHalf{}\% reach half, and \exhaustNAboveThreeQ{} reach three
quarters.

The difficulty is not that most designs fail outright, since only
\exhaustFracZero{}\% produce nothing. Nearly every deletion pair produces a
little and almost none produces a lot. The tail is also structured rather than
scattered, because every one of the eight best pairs contains $\Delta$PFL, so
reaching the good region means identifying one particular reaction and then a
partner for it. That property rewards greedy search, and it is visible only
because the subspace was enumerated instead of sampled.

Table~\ref{tab:designs} makes the structure concrete. Every design found by
every method contains $\Delta$PFL, pyruvate formate-lyase, the branch point
that commits pyruvate to formate and acetyl-CoA under anaerobic conditions.
Budgeted greedy returns $\Delta$PFL alone and scores the same as random
search's three-deletion design. The table also shows why gene-level accounting
matters, since the reference design's four reactions require \litNGenes{}
deletions and the exhaustive best pair requires four, because isoenzymes
protect individual reactions.

Cardinality matters more than search polish. The validated four-deletion design
reaches \litTiterSearch{}~mM on the same oracle, roughly $2.5\times$ the best
attainable pair, and greedy extended to three deletions reaches
\bestMaxGreedyUnbudgetedSucc{}~mM, itself above the pair optimum. The gain
lives in combinations no pairwise search can reach.

\subsection{Greedy is a strong baseline here}

Greedy reaches \bestMaxGreedyUnbudgetedSucc{}~mM when run to three deletions,
above the best possible pair, and \bestGreedySucc{}~mM at the shared budget,
which makes it competitive with everything else we tried. An earlier version of
this study, over a broader 973-reaction pool, saw greedy trapped at $2.10$~mM,
and we had expected that to persist. It did not. On the declared central-carbon
pool the greedy trajectory is productive. We record the correction because the
pool produced the earlier result rather than the algorithm, and a reader
choosing a baseline should know that greedy is hard to beat on an expensive
oracle.

The mechanism that makes this landscape difficult is real and independent of
any method. The reference design's deletions are individually harmful, since
$\Delta$\textit{ldhA} alone leaves guaranteed production unchanged at $0.0525$,
the double falls to $0.0398$, the triple to $0.0307$, and only the quadruple
reaches \litFlux{}. No incremental-improvement rule can climb that path, which
is why greedy plateaus below the validated design even while doing well
relative to its peers.

\subsection{The methods do not separate at this scale}

Table~\ref{tab:main} and Fig.~\ref{fig:regret} give the comparison. On
succinate the calibrated gate has the best mean at
\bestSurrogateGatedSucc{}~mM, ahead of the identical surrogate without
calibration at \bestSurrogateMeanSucc{}~mM, the genetic algorithm at
\bestGeneticSucc{}~mM and random search at \bestRandomSucc{}~mM, and it is
level with greedy. Seed-to-seed standard deviation is comparable to the mean,
though, with individual gated runs returning $13.86$, $2.88$ and $10.45$~mM, so
\nSeeds{} seeds leave none of these differences resolvable. On ethanol
(Fig.~\ref{fig:regret_etoh}) the methods are indistinguishable outright, and
random search's apparent lead rests on a single seed reaching $335$~mM while
its other two returned $164$~mM.

We therefore claim no advantage for the calibrated gate over these baselines.
The direction is consistent on the primary target and the mechanism is sound,
yet the experiment as run cannot support a ranking, and reporting one would
misrepresent three seeds as evidence. What the experiment does establish is the
benchmark: an exactly known optimum, a documented landscape, and a protocol
under which any future method can be compared on equal terms.
Section~\ref{sec:limits} states what settling the question would take.

\subsection{The pipeline recovers the literature design}

The reference succinate design \litDesign{} yields
\litFlux{}~mmol~gDW$^{-1}$h$^{-1}$ guaranteed succinate at growth
\litGrowth{}~h$^{-1}$, a \litFold{}-fold improvement over the anaerobic wild
type at \wtFluxAnaer{}, and \litTiter{}~mM titer at report fidelity. No method
was given this design. It is the external validity check available without a
wet lab, and its reachability inside the pool is verified before search rather
than assumed.

\section{Results: Drug Manufacturing}
\label{sec:stage2}

\begin{table}[t]
\caption{Calibrated Raman soft sensing of the offline penicillin assay, batch-wise splits, mean $\pm$ s.d. over \nSeeds{} seeds. Coverage confidence intervals resample batches, not rows, because rows inside a batch hit and miss together.}
\label{tab:raman}
\centering
\begin{tabular}{rrrr}
\hline
Nominal & Coverage & 95\% CI & Mean width (g/L) \\
\hline
0.80 & 0.803 $\pm$ 0.030 & [0.772, 0.836] & 1.538 \\
0.90 & 0.908 $\pm$ 0.032 & [0.884, 0.930] & 2.592 \\
0.95 & 0.954 $\pm$ 0.026 & [0.937, 0.970] & 4.822 \\
\hline
\end{tabular}
\end{table}

\begin{figure}[t]
\centering
\includegraphics[width=\columnwidth]{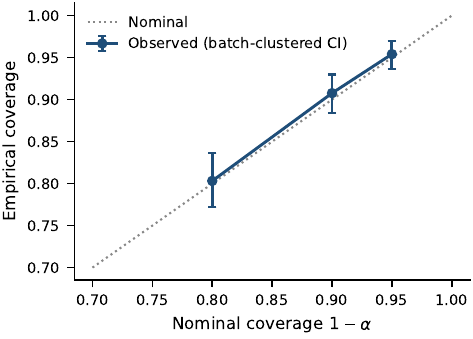}
\caption{Empirical against nominal coverage for calibrated Raman prediction of
the offline penicillin assay, with confidence intervals from a bootstrap that
resamples batches. A row-wise bootstrap would report intervals several times
narrower and would overstate the evidence, because rows inside a batch hit and
miss together.}
\label{fig:calibration}
\end{figure}

IndPenSim supplies \indpenBatches{} industrial-scale penicillin batches with
\indpenChannels{} Raman channels per sample~\cite{goldrick2019indpensim}. The
offline assay appears on \indpenRows{} samples, about 1.8\% of rows, roughly
every 12~h against a 0.2~h control interval, so the cheap-signal and
expensive-label structure of Section~\ref{sec:problem} recurs without our
arranging it. Batch structure is recovered from the elapsed-time column,
because the column labelled as a batch reference in this release takes only two
distinct values across the whole file, and using it would collapse
\indpenBatches{} fermentations into two groups and make batch-wise splitting
impossible.

\subsection{The benchmark is saturated}

Under batch-wise splits, with \ramanTrain{} training, \ramanCal{} calibration
and \ramanTest{} test samples over \ramanTestBatches{} held-out batches, an
off-the-shelf gradient booster attains RMSE \ramanRMSE{}~g/L and $R^2$ of
\ramanRsq{}, against a target standard deviation near 10~g/L. A single Raman
channel correlates with penicillin concentration at $|r|=0.997$. This is a
property of the dataset rather than of the method. IndPenSim synthesises its
spectra from simulator state, so the inverse problem is very nearly exact,
whereas a physical Raman probe contends with fouling, temperature drift and
overlapping bands. Since IndPenSim is widely used to evaluate soft sensors, we
state plainly that it cannot discriminate between them at this task, because
any reasonable model saturates it. Accuracy figures obtained on it should not be
read as evidence about real instrumentation.

What the dataset can still support is a test of calibration, which is a claim
about interval validity rather than about accuracy, and that is what we report.

\subsection{Calibration is accurate at every level}

Empirical coverage is \ramanCovEighty{} at a nominal 0.80, \ramanCovNinety{} at
0.90 and \ramanCovNinetyFive{} at 0.95, with mean widths \ramanWidthEighty{},
\ramanWidthNinety{} and \ramanWidthNinetyFive{}~g/L. Table~\ref{tab:raman} and
Fig.~\ref{fig:calibration} give the full picture. Every nominal level is
bracketed by its batch-clustered confidence interval, which is what the
finite-sample guarantee predicts and a useful check that the implementation is
correct, in particular that the rank-based quantile of \eqref{eq:interval} was
used instead of a plain empirical one. Confidence intervals resample batches,
not rows, because rows inside a batch hit and miss together.

\subsection{The leakage we guarded against did not appear}

Splitting rows at random instead of by batch gives RMSE \ramanRMSErow{}~g/L
against \ramanRMSE{}~g/L for the batch-wise protocol, which is marginally
worse. We had predicted the opposite, since consecutive samples within a
fermentation are near-duplicates and a row split should score a model on data
it has effectively seen. The prediction fails here for the same reason the
benchmark is saturated: when a model generalises almost exactly, there is no
generalisation gap for a leaky split to exploit. We keep the batch-wise
protocol because it is the correct one and because the argument for it does not
depend on this dataset, and we report the measurement rather than the
expectation. On a harder soft-sensing task the inflation would be real, and
this result is no licence to split rows.

\subsection{Calibration survives a shift that removes its guarantee}

Training and calibrating only on the \fsCleanBatches{} fault-free batches and
testing on the \fsFaultyBatches{} faulty ones, \fsFaultyRows{} samples,
violates exchangeability by construction, so split conformal has no guarantee
there. Accuracy does degrade, with RMSE rising from \fsRMSEInDist{} to
\fsRMSEShifted{}~g/L, about a quarter worse. Coverage is maintained,
\fsCovInDist{} in-distribution against \fsCovShifted{} under shift, because the
intervals widen with it, from \fsWidthInDist{} to \fsWidthShifted{}~g/L. A
calibrated predictor should behave this way, declining to become confidently
wrong when the process changes. This is an empirical observation on one shift
and not a guarantee, and a more severe shift could still break it.

\subsection{The decision the calibration is for}

Trusting the Raman prediction whenever its calibrated interval is narrower than
\triageTolTight{}~g/L skips \triageSkippedTight{}\% of offline assays at a
realised error of \triageErrSkippedTight{}~g/L, against
\triageErrRandomTight{}~g/L for a width-blind rule skipping the same number at
random, roughly a quarter lower error for the same saving. Relaxing the
threshold to \triageTol{}~g/L skips \triageSkipped{}\% at
\triageErrSkipped{}~g/L versus \triageErrRandom{}~g/L random, so the advantage
narrows as the rule becomes permissive. The comparison against random skipping
is the one that carries information, since it isolates whether the calibrated
width is informative rather than whether skipping saves work. It is, and that
mechanism is the transferable part. The absolute skip rate reflects this
benchmark's easiness and should not be read as an achievable saving on a
physical probe.

\section{Negative Results}
\label{sec:negative}

Two findings redirect effort, and a third bears on how the field measures
progress.

\subsection{Amino-acid targets are unreachable by deletion}

We screened 22 products under three oxygenation regimes. Only anaerobic
fermentative products, succinate, ethanol, acetate and formate, admit
growth-coupled deletion designs. L-phenylalanine, L-tryptophan, L-tyrosine,
L-threonine, L-lysine, putrescine, 4-aminobenzoyl-glutamate and L-glutamate all
returned zero guaranteed production. The robust objective in \eqref{eq:robust}
is not the cause. Under the optimistic objective the best achievable
phenylalanine is $0.005$, identical to wild type, against a theoretical maximum
of $5.43$. Forcing flux through DAHP synthase, the canonical \textit{aroG}
over-expression target, at five levels never produces non-zero guaranteed
secretion, and deleting the competing aromatic branches is lethal without
supplementation.

The cause is structural. Amino-acid overproduction is achieved industrially by
relieving allosteric and transcriptional feedback, and a stoichiometric model
contains no representation of regulation. No choice of objective recovers
information the model does not encode. This is consistent with, and explains,
the fact that OptKnock's amino-acid results were theoretical yields under
forced-secretion assumptions rather than growth-coupled
designs~\cite{pharkya2003amino}. Constraint-based design should therefore not
be expected to deliver aromatic amino-acid strains, and work on those targets
needs models that carry regulation.

\subsection{Unconstrained search optimises the model, not the cell}

As reported in Section~\ref{sec:pool}, permitting transport and maintenance
deletions lets search reach $10.79$ by disabling ion transport and ATP
synthase, beating the validated design. Any strain-design result over an
unfiltered reaction set should be read with this in mind.

\subsection{The public penicillin soft-sensing benchmark is saturated}

An off-the-shelf gradient booster reaches an $R^2$ of \ramanRsq{} on
batch-wise splits, and a single Raman channel correlates with penicillin at
$|r|=0.997$, because IndPenSim synthesises spectra from simulator state instead
of modelling an instrument. The dataset remains valuable for control and
monitoring studies, and we use it here for a calibration claim, which concerns
interval validity rather than accuracy. A soft-sensor accuracy result obtained
on it does not transfer to a physical probe, and comparative claims between
methods cannot be resolved on a task where every method is near-exact.

\section{Discussion, Limitations and Threats to Validity}
\label{sec:limits}

Everything here is \textit{in silico}. No strain was built and no fermentation
was run. Flux balance analysis assumes steady state and ignores kinetics and
regulation, and dynamic FBA adds broth dynamics with assumed Monod parameters.
Constraint-based models are not quantitative predictors of absolute titer, so
our titers should be read as relative comparisons under a fixed simulator
rather than as forecasts. The strongest external check available to us is the
recovery of an experimentally validated design, and we lean on that rather than
on any claim of wet-lab accuracy.

IndPenSim is a simulation. It is a high-fidelity and widely used model of an
industrial penicillin process, not measurements from a physical plant. Our
stage-2 conclusions concern the calibration and triage machinery, which is
data-agnostic, rather than the numerical accuracy achievable on a real Raman
probe.

The surrogate is trained and evaluated against the same simulator. We mitigate
this by holding out designs rather than rows and by reporting a second target.
We claim no transfer to a different organism or model, and the honest reading
is that we have demonstrated budget efficiency within a simulator rather than
generalisation across simulators.

Statistical strength is the binding limitation. \nSeeds{} seeds and a budget of
\oracleBudget{} oracle calls were chosen to keep total compute near an hour,
and the method comparison is unresolved as a result. With per-method standard
deviations comparable to the means, three seeds cannot separate the calibrated
gate from greedy or from the uncalibrated surrogate. A power calculation on the
observed spread, an s.d. near $5.7$~mM against an observed gap near $3$~mM,
implies roughly 30 seeds per method per target to detect an effect of that size
at conventional levels, about $10\times$ our compute, or some twelve hours on
the same hardware. That is the experiment we would run next, and we prefer to
name it over presenting three seeds as though they settled something.

Several results do not depend on seed count: the exhaustive $k\le2$ optimum,
the landscape sparsity, the recovery and gene-level cost of the validated
design, the integrator convergence table, and all three negative results. Those
are exact enumerations or deterministic computations.

We optimise guaranteed production \eqref{eq:robust}. Reporting the optimistic
value instead would raise every number and weaken every guarantee, so we give
both and leave the difference visible.

A calibrated gate showing no advantage over an uncalibrated surrogate at
adequate seed count would reduce the methodological contribution to a
restatement of surrogate-assisted search, and the paper would stand on its
benchmark and its negative results alone. We consider that outcome live, since
our data are directionally favourable and statistically silent. Publishing the
benchmark and the protocol is what lets the question be settled, by us or by
someone else, instead of argued from a table of three seeds.

\section{Conclusion}
\label{sec:conclusion}

Strain design and bioprocess operation share an economic structure: a cheap
signal is plentiful and the informative measurement is expensive. Treating both
as budgeted optimisation against an expensive oracle lets one set of machinery
address both, and calibrating the surrogate's uncertainty is what would make
the budget-allocation decision defensible rather than heuristic.

What we can claim is a benchmark rather than a winner. On a genome-scale
\textit{E. coli} model, exhaustive enumeration at cardinality two fixes the
best attainable pair exactly, the landscape is characterised, the validated
succinate design is recovered without being supplied, and its true genetic cost
is \litNGenes{} deletions rather than the \litNRxn{} reactions usually quoted.
Against that reference, and at the scale we could afford, the calibrated gate
is directionally ahead on the primary target and statistically
indistinguishable from greedy, so we report an unresolved comparison and the
experiment that would resolve it.

Three negative results travel further than the comparison does. Pharmaceutical
amino-acid targets are out of reach for deletion-based design in stoichiometric
models, because those models contain no regulation. Unfiltered reaction sets
invite search to exploit the model instead of engineering the cell. And the
public penicillin soft-sensing benchmark is saturated, so accuracy reported on
it says little about a physical instrument.

Code and configuration reproduce every number from the two public data sources
with fixed seeds, and the same harness accepts a new method without
modification.

\bibliographystyle{IEEEtran}
\bibliography{refs}

\end{document}